\documentclass[11pt]{article}
\usepackage[T1]{fontenc}
\usepackage{lmodern}
\usepackage[margin=1in]{geometry}
\usepackage{amsmath,amssymb,amsthm,mathtools}
\usepackage{microtype}
\usepackage{enumitem,needspace}
\usepackage[hidelinks]{hyperref}

\newtheorem{theorem}{Theorem}
\newtheorem{lemma}[theorem]{Lemma}
\newtheorem{proposition}[theorem]{Proposition}
\newcommand{\E}{\mathbb{E}}
\newcommand{\Prob}{\mathbb{P}}
\newcommand{\ceil}[1]{\left\lceil #1\right\rceil}
\newcommand{\floor}[1]{\left\lfloor #1\right\rfloor}
\newcommand{\err}{\operatorname{err}}
\setlist[enumerate]{leftmargin=*,itemsep=3pt,topsep=4pt}
\allowdisplaybreaks[2]

\title{\vspace{-1.2em}Polynomial-Time Generalized Sorting\\via Compressed Error Isolation}
\author{Brendan Mumey\thanks{Gianforte School of Computing, Montana State University, Email: {\tt brendan.mumey@montana.edu}. Support through NSF award 230990.}}
\date{December 3, 2026}
\hypersetup{pdftitle={Polynomial-Time Generalized Sorting via Compressed Error Isolation},pdfauthor={Brendan Mumey},pdfsubject={Generalized sorting; query complexity; polynomial-time algorithms}}

\begin{document}
\maketitle
\vspace{-1.3em}
\begin{abstract}
In generalized sorting, comparisons are restricted to the edges of a known undirected graph on $n$ vertices, and the unknown total order is promised to form a Hamiltonian path in that graph. Khanna, Putterman, and Song recently obtained an expected $O(n\log^4 n)$ comparison bound, leaving polynomial running time as an open question. We give a randomized polynomial-time algorithm attaining the same comparison bound. Our main ingredient is a polynomial-time error-isolation procedure: we query sampled stars, order their centers using certified two-edge paths, and compress the ordered list of centers by a greedy neighborhood-coverage rule. The compressed list determines a small family of possible postponement sets and covers every prediction error in the sampled stars. A union bound over this family replaces the exponential permutation search. Combining repeated error isolation with the prediction-repair theorem of Lu, Ren, Sun, and Zhang yields the result.
\end{abstract}

\section{Introduction}

Let $G=(V,E)$ be a known undirected simple graph with $|V|=n$. There is an unknown strict total order $\prec$ on $V$. A comparison of an edge $\{u,v\}\in E$ reveals whether $u\prec v$ or $v\prec u$. The objective is to recover the total order, under the promise that every consecutive pair in that order is an edge of $G$.

Khanna, Putterman, and Song~\cite{KPS} established an expected $O(n\log^4 n)$ comparison bound for this problem. Their algorithm constructs an accurate prediction of the orientation of every edge and then uses an existing prediction-repair algorithm. The prediction-construction step searches over permutations of sampled vertices; obtaining polynomial computation with a near-linear comparison bound is explicitly posed as an open problem in~\cite[Section~1.2]{KPS}.

\begin{theorem}[Main theorem]\label{thm:main}
There is an always-correct randomized polynomial-time algorithm for generalized sorting that uses $O(n\log^4(n+1))$ comparisons in expectation, for every graph and every compatible hidden total order.
\end{theorem}

We retain the prediction-construction framework of~\cite{KPS} but replace its error-isolation procedure. The new procedure acquires the full stars of sampled error endpoints. We distinguish the stars whose orientations are \emph{learned} from the much smaller set of stars whose centers are \emph{retained} to define a predictor. Only the retained stars contribute to the budget of postponed edges. The compression lemma in Section~\ref{sec:compression} makes this distinction precise and proves that any topological ordering of a suitable certified DAG suffices.

The prediction-construction result we will prove is the following, in the form of~\cite[Lemma~1.2]{KPS} with an additional polynomial-time guarantee. It does not require a Hamiltonian path.

\begin{proposition}[One prediction phase]\label{prop:phase}
For any subset $F\subseteq E$, there is a randomized polynomial-time procedure that returns a set $F'\subseteq F$ and predicted orientations on $F\setminus F'$ such that:
\begin{enumerate}[label=(\roman*)]
\item $|F'|\le |F|/2$ for every outcome of the randomness;
\item the expected number of incorrectly predicted edges in $F\setminus F'$ is $O(n)$;
\item the number of comparisons is $O(n\log^3(n+1))$ for every outcome of the randomness.
\end{enumerate}
\end{proposition}

\paragraph{Prediction and certification.}
A prediction is an arbitrary assignment of orientations to physical edges. It is not a certified relation. An edge is an error if its predicted orientation differs from its true orientation. We retain the global transitive closure of all actual comparison answers. A request for a previously queried or certified physical edge can be answered without another physical comparison. For the upper bounds below, we count all comparison requests, even repeated ones, except where explicitly using a bound on the number of distinct physical queries. All sampling is over the specified edge set, including edges whose answers are already known. The hidden order is fixed throughout; expectations are over algorithmic randomness.

\section{Compressed error isolation}\label{sec:compression}

We first work with a bipartite prediction graph $K=(L\mathbin{\dot\cup}R,E_K)$ in which every edge is predicted to point from $L$ to $R$. The true orientations are induced by the hidden order. We allow the vertices of $K$ to be copies of original vertices, as will occur in Section~\ref{sec:phase}. Each copy inherits the true rank of its original vertex, and every edge connects copies of distinct originals. Each comparison of a copy-edge is a comparison of its original physical edge. In particular, a directed path of true comparisons has strictly increasing true ranks.

For $v\in R$, let $N(v)\subseteq L$ be its neighborhood and let
\[
 B(v)=\{u\in N(v): v\prec u\}
\]
be its error-neighbor set, where the order notation refers to inherited ranks when vertices are copies. Querying the \emph{star} of $v$ means learning the true orientations of all its incident edges in $K$.

Fix a nonnegative integer quota $t$. Given an ordered list $T=(s_1,\ldots,s_a)$ of distinct right vertices whose stars have been queried, define a postponement set $C(T)\subseteq E_K$ as follows.
\begin{enumerate}[label=\arabic*.]
\item Mark the left vertices in $\bigcup_{s\in T}B(s)$.
\item Assign each unmarked left vertex $u$ the score
\[
 \sigma_T(u)=\min\{i:u\in N(s_i)\},
\]
with score $+\infty$ if the set is empty. Fix a total tie-breaking order on $L$ once and for all.
\item Include in $C(T)$ every edge incident to a marked left vertex. For each right vertex, also include the edges to its $t$ highest-scoring unmarked neighbors, or to all such neighbors if fewer than $t$ exist.
\end{enumerate}
The list $T$ is ordered for the purpose of computing scores; this does not assert that $T$ is in the hidden order.

\Needspace{12\baselineskip}
\begin{lemma}[Star compression]\label{lem:compression}
Let $S\subseteq R$ be any set of right vertices, and suppose all their stars have been queried. In polynomial time one can construct an ordered sublist $T$ of distinct vertices of $S$ such that
\begin{equation}\label{eq:length}
 |T|\le \floor{\frac{|L|}{t+1}},
\end{equation}
and $C(T)$ contains every error edge incident to a vertex of $S$.

Moreover, if $K$ has maximum degree at most $d$ and $|B(v)|\le b$ for every $v\in R$, then
\begin{equation}\label{eq:mass}
 |C(T)|\le |T|bd+|R|t.
\end{equation}
\end{lemma}

\begin{proof}
Construct a directed graph on $S$ by inserting an arc $v\to s$ whenever
\begin{equation}\label{eq:arc}
 B(v)\cap\bigl(N(s)\setminus B(s)\bigr)\ne\varnothing.
\end{equation}
A witness $u$ in this intersection certifies $v\prec u\prec s$. Consequently the graph is acyclic, including when several copies represent the same original vertex. All its arcs can be computed from the queried stars.

Take any topological ordering of this DAG. Scan $S$ in that order, maintaining a hit set $X\subseteq L$, initially empty, and a list $T$, initially empty. On visiting $v$:
\begin{itemize}[leftmargin=*,itemsep=2pt,topsep=3pt]
\item if $|N(v)\setminus X|>t$, append $v$ to $T$ and set $X\gets X\cup N(v)$;
\item otherwise, skip $v$ without changing $X$ or $T$.
\end{itemize}
Each appended vertex contributes at least $t+1$ new elements to $X$, proving~\eqref{eq:length}. Use the resulting list $T$ to define $C(T)$ as above. In particular, only vertices retained in $T$ contribute marks.

To prove coverage, consider an arbitrary error edge $\{u,v\}$ with $u\in L$ and $v\in S$. If $u$ is marked, the edge belongs to $C(T)$. Suppose that $u$ is unmarked. Then $v$ cannot have been retained, since retaining $v$ would mark $u$.

Let $X_v$ be the hit set just before $v$ was scanned. We claim that $u\notin X_v$. Otherwise some earlier retained vertex $s$ has $u\in N(s)$. Since $u$ is unmarked, $u\notin B(s)$; since $\{u,v\}$ is an error, $u\in B(v)$. Equation~\eqref{eq:arc} therefore gives the arc $v\to s$, contradicting the topological ordering in which $s$ was scanned before $v$.

Because $v$ was skipped, $|N(v)\setminus X_v|\le t$. Every unmarked neighbor of $v$ that belongs to $X_v$ has a strictly smaller final score than $u$: its first retained neighbor was scanned before $v$, whereas $u$ has no such earlier neighbor. Thus every unmarked neighbor of $v$ with score at least $\sigma_T(u)$ belongs to $N(v)\setminus X_v$, a set of size at most $t$ containing $u$. It follows that the edge to $u$ is among the $t$ selected edges at $v$, regardless of the tie-breaking rule. This proves coverage of every error edge in the queried stars.

Finally, at most $|T|b$ left vertices are marked, each of degree at most $d$. The additional selections at right vertices contribute at most $|R|t$ edges, proving~\eqref{eq:mass}. Computing intersections, topologically sorting, scanning the stars, and forming $C(T)$ all take polynomial time.
\end{proof}

The lemma does not require $S$ to be in its true relative order, nor does it depend on a Hamiltonian path in $K$. Querying additional stars gives more precedence constraints but need not increase the size of the retained list. This is what allows the same sample to be used for both constructing and validating the postponement set.

\Needspace{11\baselineskip}
\begin{lemma}[One isolation pass]\label{lem:isolation}
Suppose $K$ has at most $nd$ edges, $|L|,|R|\le 2n$, and maximum degree at most $d$, where $d\ge1$. Let $w$ be the number of errors. For any quota $t\ge0$, there is a randomized polynomial-time pass which postpones a set of edges $C$ and leaves $w'$ errors in $E_K\setminus C$. Set
\begin{equation}\label{eq:sample}
 a_0=\floor{\frac{|L|}{t+1}},\qquad
 M=4\bigl(a_0\ceil{\log_2(|R|+1)}+5\bigr).
\end{equation}
Then the pass makes at most $33dM$ comparison requests and satisfies
\begin{equation}\label{eq:contraction}
 \E[w']\le \tfrac12 w+n.
\end{equation}
If every right vertex has at most $b$ error neighbors, then $|C|\le a_0bd+|R|t$ for every outcome.
\end{lemma}

\begin{proof}
If $E_K$ is empty, return $C=\varnothing$. Otherwise sample edges of $K$ independently and uniformly, with replacement, and query each sampled edge. Keep the first $M$ error edges encountered, counting repetitions. Stop after at most $32dM$ draws; if fewer than $M$ errors have been collected, return $C=\varnothing$.

If sampling succeeds, let $S$ be the distinct right endpoints of the collected error edges. Query every star centered at $S$, and apply Lemma~\ref{lem:compression} to obtain $C=C(T)$. The star queries use at most $dM$ requests, so the stated request bound holds even for unsuccessful passes. The postponement bound follows from~\eqref{eq:length} and~\eqref{eq:mass} (and is trivial for an unsuccessful pass).

We prove the expected error bound for the fixed entry graph and fixed true orientations. For the analysis, consider an infinite sequence of independent uniform edge draws. If $w\ge n$, the expected number of draws to obtain $M$ errors is
\[
 M\frac{|E_K|}{w}\le dM.
\]
The probability of exceeding the cap is at most $1/32$ by Markov's inequality. The first $M$ errors in the infinite sequence are independent uniform samples from the error set.

Consider the fixed family of all postponement sets $C(T)$ associated with ordered lists of at most $a_0$ distinct elements of $R$. In defining this family for the analysis, use the fixed true error-neighbor sets to compute marks, whether or not those stars have been queried. A list can be encoded by $a_0$ entries from $R$ and a padding symbol. Thus the family contains at most $(|R|+1)^{a_0}$ sets. Its size does not depend on the realized sample.

For any fixed set in this family missing more than $w/4$ errors, the probability that it contains all $M$ independent error samples is at most $(3/4)^M\le e^{-M/4}$. Let $\mathcal{B}$ be the event that some set in the family both misses more than $w/4$ errors and contains all $M$ sampled errors. A union bound gives
\[
 \Prob(\mathcal{B})\le (|R|+1)^{a_0}e^{-M/4}\le e^{-5}<1/32,
\]
using~\eqref{eq:sample} and $\log_2 x\ge\ln x$ for $x\ge1$.

Whenever sampling succeeds, Lemma~\ref{lem:compression} ensures that the output contains all collected errors. Hence, outside the union of the cap-failure event and the event $\mathcal{B}$, at most $w/4$ errors remain. The probability of this union is at most $1/16$ when $w\ge n$. Since $w'\le w$ always, in this case
\[
 \E[w']\le \frac{w}{4}+\frac{w}{16}\le\frac{w}{2}.
\]
When $w<n$, use $w'\le w$. Both cases imply~\eqref{eq:contraction}.

Notice that the consistency bound was applied to the first $M$ errors of the infinite sequence, not to a distribution conditioned on the cap succeeding. This justifies using the union bound and the cap-failure bound together. All operations are polynomially bounded.
\end{proof}

\section{A polynomial-time prediction phase}\label{sec:phase}

We now prove Proposition~\ref{prop:phase}. The coarse prediction, degree reduction, and preprocessing follow the framework of~\cite[Sections~3.1--3.3]{KPS}; the isolation passes use Lemma~\ref{lem:isolation} instead of permutation search. We include the parameter choices and the complete accounting.

Fix an arbitrary edge subset $F$ with $f=|F|$, and suppose $n\ge2$. Put
\begin{equation}\label{eq:params}
 h=\ceil{\log_2(n+1)},\quad J=2h,\quad d=\ceil{f/n},\quad \gamma=4096.
\end{equation}
If $d<2\gamma J^2$, query every edge of $F$, predict all their orientations correctly, and set $F'=\varnothing$. This costs $f=O(n\log^2(n+1))$ comparisons. This also covers the empty set.

For the rest of the proof assume $d\ge2\gamma J^2$. In particular, $f\ge n$, $nd\le f+n\le2f$, and $d\le n$. Define
\begin{equation}\label{eq:quotas}
 b=\floor{\frac{d}{\gamma J^2}},\qquad
 t=\floor{\frac{d}{64J}}.
\end{equation}
Both are positive integers, and $b\ge d/(2\gamma J^2)$.

\subsection{A coarse prediction}

Take
\[
 M_0=\ceil{\frac{64d}{b}(n+12)h}
\]
independent uniform samples from $F$ with replacement and query their orientations. Choose any total ordering $\widehat\prec$ consistent with these answers, for example a topological ordering of the certified comparison DAG. Predict each edge of $F$ according to $\widehat\prec$. Let $w_0$ be the number of errors in this prediction.

For a fixed ordering with more than $fb/(64d)$ errors, the probability of consistency with all $M_0$ samples is at most $\exp(-M_0b/(64d))$. Taking a union bound over the at most $n!$ orderings and using $h\ge\ln(n+1)$ gives
\begin{equation}\label{eq:coarse}
 \Prob\left[w_0>\frac{fb}{64d}\right]
 \le n!\,e^{-(n+12)h}\le(n+1)^{-12}.
\end{equation}
The actual procedure only performs a topological sort; the enumeration of all orderings is exclusively part of the analysis. Since $d/b=O(J^2)$, this step uses $O(n\log^3(n+1))$ requests.

\subsection{A bounded-degree bipartite prediction graph}

For every predicted edge $u\to v$, introduce an edge between a left copy of $u$ and a right copy of $v$. For each original vertex and each of its two roles, divide the incident edges into groups of size at most $d$ and use a separate copy for each nonempty group. This transformation makes the maximum degree at most $d$. The number of left copies is at most
\[
 \sum_{u\in V}\ceil{\frac{\deg^+_{\widehat\prec,F}(u)}{d}}\le n+\frac fd\le2n,
\]
where $\deg^+_{\widehat\prec,F}(u)$ counts the predicted outgoing edges of $u$ in $F$. The same bound applies to the right copies using predicted incoming degrees. The transformation preserves a bijection between copy-edges and edges of $F$, including their error status. All edges are predicted from left to right, as required by Lemma~\ref{lem:isolation}.

\subsection{Postpone right stars with many errors}

In the bipartite graph before any postponements, let $b_v=|B(v)|$ be the true number of errors incident to a right vertex $v$. These numbers need not be known to the algorithm. Draw
\[
 M_1=\ceil{512(f/b)h}
\]
independent uniform edges with replacement. Query their orientations and let $Z_v$ count the error draws incident to $v$. Flag $v$ if $Z_v\ge M_1b/(2f)$, and postpone all edges incident to flagged right vertices.

We have $Z_v\sim\operatorname{Bin}(M_1,b_v/f)$. If $b_v\ge b$, then $\E Z_v\ge M_1b/f$. The probability that $v$ is not flagged is at most $\exp(-M_1b/(8f))\le e^{-64h}$ by the lower-tail Chernoff bound. If $b_v<b/4$, then $Z_v$ is stochastically dominated by $\operatorname{Bin}(M_1,b/(4f))$, of mean $\mu=M_1b/(4f)\ge128h$. The flag threshold is $2\mu$, so the upper-tail Chernoff bound gives probability at most $e^{-\mu/3}\le e^{-128h/3}$ of flagging such a vertex. A union bound over the at most $2n$ right vertices gives a failure probability at most $(n+1)^{-12}$ for the following event:
\begin{equation}\label{eq:flag}
 \begin{gathered}
 \text{every right vertex with } b_v\ge b\text{ is flagged, and}\
 \text{no right vertex with } b_v<b/4\text{ is flagged.}
 \end{gathered}
\end{equation}
This bound holds conditional on the coarse prediction and the split graph, because the draws for this step are fresh.

Call the preprocessing \emph{good} if both the bound $w_0\le fb/(64d)$ and~\eqref{eq:flag} hold. The probability of bad preprocessing is at most $2(n+1)^{-12}$. On good preprocessing, the number of flagged right vertices is at most $4w_0/b$, because their error-neighbor sets count disjoint sets of edges. The initial postponements therefore contain at most
\begin{equation}\label{eq:flagmass}
 \frac{4w_0d}{b}\le\frac f{16}
\end{equation}
edges, and every remaining right vertex has fewer than $b$ errors. This step makes $M_1=O(n\log^3(n+1))$ requests, since $f\le nd$ and $d/b=O(J^2)$.

\subsection{Repeated isolation and a deterministic postponement cap}

Let $K$ be the surviving bipartite graph after the initial postponements. Keep its inherited predictions fixed. Run the pass of Lemma~\ref{lem:isolation} a total of $J$ times, with quota $t$ from~\eqref{eq:quotas}. After each pass, remove its returned postponement set from the current graph. Each pass uses the current graph as its frozen entry graph and fresh independent randomness. It never revises the predictions on that graph.

At the end, let $F'$ be the union of the postponed edges (mapped back to $F$), including the initial postponements. If $|F'|>f/2$, replace $F'$ by the empty set. In either case, output the original coarse predictions on $F\setminus F'$. This cap guarantees that at least half the edges receive predictions even on bad preprocessing. Replacing the postponement set does not discard any actual comparison answers.

We next show that on good preprocessing the cap never changes the output, no matter what happens in the isolation passes. For every such pass the number of retained landmarks is bounded by
\[
 a_0\le\frac{2n}{t+1}<\frac{128nJ}{d}.
\]
The maximum degree and maximum right error degree cannot increase when edges are removed. Lemma~\ref{lem:isolation} therefore bounds the postponed mass in each pass by
\begin{align*}
 a_0bd+|R|t
 &\le \frac{128nJ}{d}\frac{d}{4096J^2}\,d
      +2n\frac{d}{64J}\\
 &=\frac{nd}{16J}.
\end{align*}
Together with~\eqref{eq:flagmass}, this gives
\begin{equation}\label{eq:totalmass}
 |F'|\le \frac f{16}+J\frac{nd}{16J}\le\frac{3f}{16}<\frac f2.
\end{equation}
Thus the cap is only a safeguard for rare preprocessing failures.

\subsection{Expected errors and comparison bound}

Condition on any particular good preprocessing transcript. Let $W_j$ be the number of errors in the surviving graph after $j$ isolation passes, with $W_0\le f$ denoting the number just after initial postponements. From~\eqref{eq:contraction}, conditional on the full entry state of pass $j+1$,
\[
 \E[W_{j+1}\mid\text{entry state}]\le \tfrac12 W_j+n.
\]
Iterating this inequality gives
\begin{equation}\label{eq:iterated}
 \E[W_J\mid\text{preprocessing transcript}]
 \le 2^{-J} f+2n\le 2n+1,
\end{equation}
since $2^J\ge(n+1)^2$ and $f\le n^2$. By~\eqref{eq:totalmass}, the cap is inactive, so $W_J$ is exactly the number of errors in the predictions output on $F\setminus F'$. On bad preprocessing this number is at most $f$. Consequently, without conditioning,
\begin{equation}\label{eq:phaseerr}
 \E[\err(F\setminus F')]
 \le 2n+1+2f(n+1)^{-12}=O(n).
\end{equation}
Here $\err(F\setminus F')$ counts errors of the output predictions, not errors whose locations are known.

For the query bound, equations~\eqref{eq:sample} and~\eqref{eq:quotas} give, in every pass,
\begin{align*}
 dM
 &=O\bigl(d(a_0+1)\log(n+1)\bigr)\\
 &=O\bigl((nJ+d)\log(n+1)\bigr)\\
 &=O(n\log^2(n+1)).
\end{align*}
This calculation uses only graph sizes, not good preprocessing. The $J=O(\log(n+1))$ passes therefore make $O(n\log^3(n+1))$ requests in total, including all unsuccessful sampling attempts. Adding the coarse-prediction and flagging steps gives the same order of magnitude.

The copy construction, bounded sampling loops, topological sorts, and set operations all take polynomial time. Together with the unconditional cap, the preceding estimates prove Proposition~\ref{prop:phase}.

\Needspace{5\baselineskip}
\section{Complete sorting}\label{sec:finish}

\begin{proof}[Proof of Theorem~\ref{thm:main}]
Start with $F=E$. Apply Proposition~\ref{prop:phase}, fix the returned predictions on $F\setminus F'$, and replace $F$ by $F'$. Repeat until $F$ is empty. Since the number of postponed edges decreases by at least a factor of two in every nonempty phase and $|E|\le\binom n2$, there are $O(\log(n+1))$ phases. All phase bounds hold for each fixed entry subset and its previously acquired information. Thus conditional expectation and summation over the phases give a full prediction $P$ of the physical edge orientations with
\begin{equation}\label{eq:predictor}
 \E[w(P)]=O(n\log(n+1)),\qquad
 Q_{\mathrm{pred}}=O(n\log^4(n+1)),
\end{equation}
where $w(P)$ counts errors in $P$ and $Q_{\mathrm{pred}}$ is the number of comparison requests used to construct it. The latter bound is unconditional. The full prediction need not be acyclic because its edges may come from different phases.

By the prediction-repair theorem of Lu, Ren, Sun, and Zhang~\cite[Theorem~1 and Section~3]{LRSZ}, a generalized-sorting instance supplied with arbitrary predicted edge orientations can be sorted in randomized polynomial time using $O(n\log n+w)$ probes with probability at least $1-1/n$, where $w$ is the number of prediction errors. Its correctness is unconditional; the probability bound concerns only its probe count. In particular, the result does not require the prediction to be acyclic.

Run that algorithm on the \emph{original} comparison graph with prediction $P$ and fresh randomness. For clarity, one may simulate its original logical state and certificate tests from scratch, while answering each physical-edge request from the retained cache whenever possible. This reproduces its behavior without losing any globally certified information. In particular, its restricted reachability tests are unchanged. Conditional on any fixed $P$ and the preceding transcript, its high-probability probe bound applies. On the exceptional event, the number of additional distinct physical comparisons is at most $\binom n2$ by caching. Therefore the conditional expected number of additional physical comparisons is
\[
 O(n\log(n+1)+w(P))+\frac1n\binom n2
 =O(n\log(n+1)+w(P)).
\]
Averaging using~\eqref{eq:predictor} proves an expected $O(n\log(n+1))$ additional comparison bound. The prediction-repair algorithm recovers the true Hamiltonian order. If an explicit path certificate is desired, learning its $n-1$ consecutive edge orientations costs at most $n-1$ further comparisons.

All stages run in polynomial time. Thus the total expected number of physical comparisons is $O(n\log^4(n+1))$. Only the final repair uses the Hamiltonian-path promise. The case $n\le1$ is immediate.
\end{proof}

\paragraph {\bf Acknowledgements:} The author thanks Manuel Cáceres, Andreas Grigorjew and Juha Harviainen for helpful discussions on generalized sorting.

\paragraph {\bf AI disclosure:}
OpenAI's ChatGPT was used extensively in the research and preparation of this manuscript, including exploration of algorithmic approaches, development of the compressed error-isolation algorithm and its mathematical proofs, computational checks, and drafting and editing the paper. The author directed the research and is responsible for the correctness of the results and the final content of the manuscript.

\end{document}